\documentclass[lettersize,journal]{IEEEtran}
\usepackage{amsmath,amsfonts}
\usepackage{array}
\usepackage{textcomp}
\usepackage{stfloats}
\usepackage{url}
\usepackage{verbatim}
\usepackage{graphicx}
\usepackage{cite}
\usepackage[numbers]{natbib}
\usepackage{amssymb}
\usepackage{caption}
\usepackage{bm}
\usepackage{multirow}
\usepackage{tabularray}
\usepackage{booktabs}
\usepackage{tabularx}
\usepackage{xurl}
\usepackage{physics}
\usepackage{float}
\usepackage[usenames,dvipsnames]{xcolor}
\usepackage{etoolbox} 
\usepackage{listofitems}
\usepackage{chngpage}
\usepackage{color}
\usepackage{soul}
\usepackage{eurosym}
\usepackage{tablefootnote}
\usepackage[short]{optidef}
\usepackage{orcidlink}
\usepackage{tikz} 
\usetikzlibrary{calc, arrows.meta, intersections, patterns, positioning, shapes.misc, fadings, through,decorations.pathreplacing, snakes, shapes.geometric, arrows}

\newcolumntype{P}[1]{>{\centering\arraybackslash}p{#1}}
\DeclareFontFamily{U}{mathx}{\hyphenchar\font45}
\DeclareFontShape{U}{mathx}{m}{n}{
	<5> <6> <7> <8> <9> <10>
	<10.95> <12> <14.4> <17.28> <20.74> <24.88>
	mathx10
}{}
\DeclareFontSubstitution{U}{mathx}{m}{n}

\tikzstyle{descript} = [text=black, align=center, minimum height=1.8cm, align=center, outer sep=0pt, font=\footnotesize]
\tikzstyle{activity} = [align=center, outer sep=1pt]
\colorlet{myred}{red!80!black}
\colorlet{myblue}{blue!80!black}
\colorlet{mygreen}{green!60!black}
\colorlet{mydarkred}{myred!40!black}
\colorlet{mydarkblue}{myblue!40!black}
\colorlet{mydarkgreen}{mygreen!40!black}
\tikzstyle{node}=[very thick,circle,draw=myblue,minimum size=22,inner sep=0.5,outer sep=0.6]
\tikzstyle{connect}=[->,mydarkblue,shorten >=1]
\tikzset{
	node 1/.style={node,mydarkgreen,draw=mygreen,fill=mygreen!25},
	node 2/.style={node,mydarkblue,draw=myblue,fill=myblue!20},
	node 3/.style={node,mydarkred,draw=myred,fill=myred!20},
}

\tikzstyle{arrow} = [thick,->,>=stealth]

\graphicspath{{figs/}}

\begin{document}

\title{Per-minute Model Predictive Control for Implicit Balancing with Battery Energy Storage Systems}

\author{Arnaud Verstraeten$^{\orcidlink{0009-0002-1941-3633}}$, Maria Margarida Mascarenhas$^{\orcidlink{0009-0003-7327-1362}}$, Erik Delarue$^{\orcidlink{0000-0003-1798-1274}}$, and Hussain Kazmi$^{\orcidlink{0000-0002-7765-8068}}$
\thanks{Arnaud Verstraeten, Maria Margarida Mascarenhas, and Hussain Kazmi are with the ELECTA research group, KU Leuven, Leuven, Belgium. Arnaud Verstraeten is also with Gridual, Leuven, Belgium. Erik Delarue is with the TME branch of the Mechanical Engineering Department, KU Leuven, Leuven, Belgium. E-mail: \{arnaud.verstraeten, margarida.mascarenhas, hussain.kazmi, erik.delarue\}@kuleuven.be.}

}

\markboth{Preprint submitted for review}%
{Verstraeten \MakeLowercase{\textit{et al.}}: Per-minute model predictive control for implicit balancing with BESS}

\maketitle
\bstctlcite{BSTcontrol}

\begin{abstract}
In bidding zones with a single imbalance price system, balance responsible parties may deviate from their nominated volumes to obtain a profitable out-of-balance position, which is commonly referred to as implicit balancing. To support such decisions within a settlement period, transmission system operators may publish live system updates. Focusing on the integration of per-minute system information, we first develop a machine learning ensemble to forecast imbalance prices with a horizon of two hours. Real-time information improves the forecast mean absolute error by 40\% on average in the first quarter hour of the horizon. Then, we use these predictions in a model predictive control strategy of a price-taking battery. Compared to quarter-hourly control, the per-minute approach improves the gross balancing profit with 8.6\%, achieving 63.7\% of the perfect foresight benchmark. The proposed control strategy mitigates the system imbalance with 83.4\% of its actions, proving the value of implicit balancing to system operators. As more European countries adopt single imbalance price systems, this work provides valuable insights into the benefits of publishing balancing information in real-time.
\end{abstract}

\begin{IEEEkeywords}
Battery energy storage, deep learning, ensemble forecasting, imbalance price forecasting, implicit balancing, model predictive control, real-time market data.
\end{IEEEkeywords}

\section{Introduction}

\subsection{Balancing in a Decarbonising Power System}
\IEEEPARstart{I}{n} line with Europe's climate neutrality ambitions by 2050, many power systems have accelerated the rollout of variable renewable generation technologies, such as wind turbines and solar PV panels. The output of these assets depends on variable weather conditions, so that forecast errors of solar irradiance and wind speeds can potentially lead to large imbalances in the portfolios of Balance Responsible Parties (BRPs) \cite{goodarziImpactRenewableEnergy2019}. Within a bidding zone, BRPs are typically exposed to similar weather events and forecast errors, so that the total system imbalance also fluctuates with weather conditions. Consequently, the task of balancing electricity supply and demand has become more complex for Transmission System Operators (TSOs). Large unexpected imbalance volumes can force the TSO to activate costly balancing reserves. In turn, expensive balancing measures translate into volatile imbalance prices, which amplify the financial risk exposure of renewable generation portfolios.

At the same time, fluctuating imbalance prices also present a financial opportunity for flexible assets, such as Battery Energy Storage Systems (BESSs), residential heat pumps, or curtailable PV systems. With an accurate short-term forecast of the imbalance price, flexible asset operators can deviate from their nominated position in an informed, potentially risk-aware fashion to benefit from imbalance price volatility \cite{bottieauVeryShortTermProbabilisticForecasting2020}. In recent years, this phenomenon has increased in popularity in certain bidding zones, and is commonly referred to as implicit or passive balancing \cite{smetsStrategicImplicitBalancing2023}. The value creation of this strategy relies on the imbalance price signal issued by the TSO, which ideally aligns the profit-seeking balancing actions of the flexibility operator with the real-time needs of the power system.

In parallel, recent advances in machine learning research have inspired novel approaches to data-driven control strategies. In the case of implicit balancing, two main paradigms can be distinguished. The first strategy is reinforcement learning (RL), which learns the optimal policy of control actions given the state of the flexible asset and the power system \cite{madahiGamingStrategiesEuropean2025}. The second popular option is to apply model predictive control (MPC), which explicitly leverages imbalance price forecasts. As such, the MPC paradigm greatly benefits from recent progress in electricity price forecasting, where machine learning techniques such as neural networks, gradient-boosted trees, and Time Series Foundation Models (TSFMs) have steadily improved forecast accuracy~\cite{lagoForecastingDayaheadElectricity2021, lipieckiFoundationModelsElectricity2026}.

The remainder of this work focuses on implicit balancing with MPC, the second option. In this predict-then-optimize framework, imbalance price forecasting skill is combined with receding horizon optimisation to produce an effective and transparent control strategy.

\subsection{Literature Review}
On a high level, model predictive control can be split in two distinct steps: (i) generating an informative forecast, and (ii) using the prediction as input to solve an optimization problem. Despite the complementarity of the prediction and optimization steps, both topics have often been treated separately. Imbalance price forecasting has developed as its own research stream, where previous work often ignores the final value of the proposed forecasting approach. Similarly, many implicit balancing contributions treat forecasts merely as given inputs or by-products. This section gives an overview of imbalance price forecasting and implicit balancing literature, concluding with research that bridges both forecasting models and their applications.

Early works on imbalance price prediction mainly focused on the Nordic market and made use of statistical methods like ARIMA, combined with Markov models to track the balancing regime \cite{klaeboeBenchmarkingTimeSeries2015}. With this approach, the forecasting task is decomposed in two parts: tracking the balancing state, and modelling the price formation in each of these states. This method has also inspired more recent works, such as the regime-switching model in \cite{bunnAnalysisFundamentalPredictability2021}, the two-step approach in \cite{dumasProbabilisticForecastingImbalance2019}, and the two-stage method in \cite{plakasPredictionImbalancePrices2025}. 

Besides forecasting methods based on the underlying price formation, the most popular approach is currently to use data-driven machine learning models. Within this class of forecasting, there is a myriad of possible methods, including tree-based methods such as gradient boosting \cite{plakasPredictionImbalancePrices2025}, and neural architectures such as transformers \cite{bottieauInterpretableTransformerModel2022}, long short-term memory networks \cite{dengSeasonalityDeepLearning2024}, deep neural networks \cite{ganeshForecastingImbalancePrice2024}, or neural nets informed with market rules \cite{yuMarketruleinformedNeuralNetwork2026}. Very recently, this class of models has been extended with TSFMs. These are pretrained on large time series datasets, which enables zero-shot forecasting without any specific training on the target data, and have shown to be competitive with state-of-the-art benchmarks in both day-ahead (DA) and imbalance price forecasting \cite{lipieckiFoundationModelsElectricity2026, Bui_2026}. Recent research has introduced a foundation model specifically for electricity prices \cite{yuPriceFMFoundationModel2025}, although this domain-specific approach could also be classified as large-scale transfer learning for electricity price forecasting. 

As the field of imbalance price forecasting embraces data-driven prediction models, the type and quality of input data become ever more important. Currently, forecasting models mostly include lagged price information, day-ahead prices, information on the balancing state, interconnector data, or renewable generation forecasts, which are typically freely available through the platforms of the TSO or ENTSO-E\footnote{\url{https://transparency.entsoe.eu}}. Besides this stream of free data, there also exists an underexplored wealth of information in intraday auctions and orderbooks, which sits behind a paywall. So far, intraday prices have been used as input features only in \cite{narajewskiProbabilisticForecastingGerman2022}, and very recent work has started to explore the full orderbook structure \cite{yu2026intradayorderbookimbalanceprice}. Next, current literature has mostly been limited to include features with the same granularity as the imbalance price settlement. However, some TSOs publish system information at much finer time intervals, such as Elia in Belgium (every minute) and TenneT in the Netherlands (every twelve seconds), which allows to update the imbalance price forecasts as information arrives in real-time. Bottieau et al.~\cite{bottieauLogicbasedExplanationsImbalance2024} show that real-time estimates of the Belgian system imbalance can improve forecast accuracy, but they do not issue a new prediction each minute. Madahi et al.~\cite{karimimadahiNeuralNetworkassistedModel2027} use minute-level dynamics to generate forecasts of the Belgian imbalance price, but they do not show how forecast accuracy can improve within a settlement period as their decision frequency remains limited to fifteen minutes. Finally, Kocsis et al.~\cite{kocsisMinuteResolutionBalancingPriceReconstruction2026} highlight the importance of dynamics within the settlement period for Hungarian prices, but they do not create any price forecasts.

For an in-depth review of the methodology used in current imbalance price forecasting literature, the reader is referred to \cite{Verstraeten_2026}. In addition, there exist reviews centered around profit-aware and spike-resilient approaches \cite{dinlerReviewBalancingPrice2025}, and a more general review on short-term electricity price forecasting \cite{yuDeepLearningElectricity2026}.

After the imbalance price forecasting step, it is yet to be determined what the forecast value is for market participants or the TSO. In their pioneering work, Bottieau et al.~\cite{bottieauVeryShortTermProbabilisticForecasting2020} demonstrate that very short-term forecasts of the system imbalance can be used to perform risk-aware implicit balancing. Smets et al.~\cite{smetsStrategicImplicitBalancing2023} extend this work by considering stochastic system imbalance and price scenarios over a longer horizon, allowing for more optimal dispatch decisions. Potentially, implicit balancing revenues can be increased even further by simultaneously participating in the day-ahead market as in \cite{wesselRiskawareParticipationDayahead2024}, although this tends to increase financial risk.

In recent work, the relation between imbalance price forecast accuracy and downstream value creation with MPC has been studied more explicitly. The decision-focused or value-oriented paradigm shows that downstream profit does not necessarily correlate with classical forecast evaluation metrics such as mean absolute error (MAE) \cite{smetsValueorientedPriceForecasting2025}. To obtain useful imbalance price predictions, it can be more interesting to consider a forecasting model with tuned loss functions \cite{smetsValueorientedPriceForecasting2025}, or to train the forecast with a regret loss function as is commonly done in decision-focused learning \cite{smetsDecisionFocusedLearningMachine2026a}.

The same implicit balancing strategy can also be performed with reinforcement learning \cite{madahiRiskSensitiveReinforcementLearningBased2025, madahiGamingStrategiesEuropean2025}, which allows to take price-maker effects into account by incorporating the TSO's publication of balancing prices \cite{paviraniPredictingPublishingAccurate2025}. The goal of this approach is to anticipate counterproductive herding effects in the reaction to per-minute imbalance prices \cite{bruninxHerdBehaviorDecentralized2026, bruninxEveryMinuteCounts2026}. Typical limitations of the RL approach include limited leverage of future information such as price forecasts, although recent research aims to address this with model-based or MPC-guided reinforcement learning \cite{madahiModelPredictiveControlGuided2025}.

In this work, we consider the viewpoint of market participants with relatively small flexibility volumes, which justifies the price-taker assumption. This setup allows to fully leverage the benefits of an MPC strategy, including the transparent decision making based on imbalance price forecasts.

\subsection{Contributions}
To the best of our knowledge, no previous research has analyzed implicit balancing with model predictive control at the minute level. To address this research gap, this work contains the following contributions:

\begin{enumerate}
  \item We develop a per-minute ensemble forecast for the Belgian imbalance price, and show that real-time system information reduces the forecast MAE by 40\% on average in the first quarter hour of the horizon.
  \item We use this forecast to perform model predictive control on a BESS, and compare the financial results with quarter-hourly control as well as common benchmarks. This analysis provides rare insights into the end-to-end value of imbalance price forecasting for implicit balancing.
  \item Under a price-taker assumption, the effects on the general system imbalance are analyzed for different control and forecast settings.
\end{enumerate}

The remainder of this paper is organised as follows. Section~\ref{sec:imbalance} introduces the imbalance settlement and implicit balancing both at the European level and in Belgium specifically. Section~\ref{sec:method} specifies the general forecasting and control methodology, while Section~\ref{sec:setup} reports the concrete details of the case study. Section~\ref{sec:results} presents the results of the prediction and MPC performance, and a conclusion follows in Section~\ref{sec:conclusion}.

\section{Imbalance Prices and Implicit Balancing}\label{sec:imbalance}

\subsection{Imbalance Settlement in Europe}
To maintain grid stability, electricity generation and demand must be closely matched at all times. When there is a mismatch, the TSO activates the necessary balancing reserves. Every imbalance settlement period (ISP), the TSO determines an imbalance price that reflects the cost of balancing the system. In a single pricing system, BRPs that aggravate and mitigate the system imbalance (SI) face the same imbalance price. With a dual price, the imbalance price depends on the balance of the BRP's portfolio.

As part of the Electricity Balancing Guideline (EBGL)~\cite{ebgl}, the European Commission aims to harmonise the imbalance settlement across bidding zones in the EU. More concretely, Article 53.1 specifies that all TSOs should apply an ISP of 15 minutes, which is more aligned with the varying output of weather-dependent renewables. Further, Article 52.2.c states that a single pricing system should be used, although exceptions are allowed under certain conditions.

Within one bidding zone, most BRP portfolios are exposed to the same weather conditions, so that renewable production has a significant influence on the system imbalance. Across European bidding zones, however, balancing needs can vary strongly or even have an opposite sign. To exploit this balancing asymmetry as much as possible, the EBGL introduced four pan-European balancing mechanisms; the IGCC, PICASSO, MARI, and TERRE\footnote{The TERRE project closed on December 30, 2025.} platforms\footnote{\url{https://www.entsoe.eu/network_codes/eb/}} support cross-border imbalance netting, the exchange of automatic frequency restoration reserves (aFRR), manual frequency restoration reserves (mFRR), and replacement reserves, respectively, as detailed in Articles 19--22 of the EBGL.

\subsection{Implicit Balancing in Europe}\label{sec:implicit}
Just like other electricity prices, imbalance prices inevitably incentivize BRPs to adopt a certain behavior. In a dual pricing system, BRPs receive asymmetric rewards and penalties for their imbalances, so that the most interesting strategy is to keep their portfolio balanced at all times. Alternatively, with a single pricing approach, market players can create balancing value by being structurally imbalanced in the direction that mitigates the SI. Intentionally deviating from nominated positions to chase balancing profit is a well-known practice, and is typically referred to as implicit or passive balancing \cite{smetsStrategicImplicitBalancing2023}.

Besides the imbalance price system, the timing of the price publication is also a crucial lever for the TSO to encourage implicit balancing. According to Article 12.3.a of the EBGL, all TSOs must publish information on the current SI of its scheduling area as soon as possible, but no later than 30 minutes after real-time. Within Europe, Elia and TenneT (the Belgian and Dutch TSOs) encourage implicit balancing the most, as they publish updates on the system state every minute and every twelve seconds respectively. Very recently, German TSOs have communicated their interest to legally allow implicit balancing as well, after observing the phenomenon in balancing results for several years~\cite{uenb2026passive}. In addition, the Swedish TSO has made an inquiry about publishing system information closer to real time, as implicit balancing is considered as a potential source of system flexibility \cite{tolstrupStudyPassiveBalancing2026}.

\subsection{Belgian Balancing Approach}\label{sec:belgium}
In Belgium, the imbalance settlement period is equal to 15 minutes. Since January 1, 2020, Elia applies a single imbalance price. In normal circumstances, the Belgian imbalance price reflects the regulation cost, according to the imbalance price formula in \cite{elia_2024}. However, in cases of major system imbalance, Elia can add an additional incentivizing component on top of the normal imbalance price.

Under certain conditions, Elia allows and supports the practice of implicit balancing. Article 16.2 of their terms and conditions for BRPs \cite{elia_tc_recent} specifies that market players are allowed to perform implicit balancing, as long as they are able to restore their portfolio balance upon request of the TSO at any given time.

\begin{figure}[t]
  \centering
  \includegraphics[width=\columnwidth]{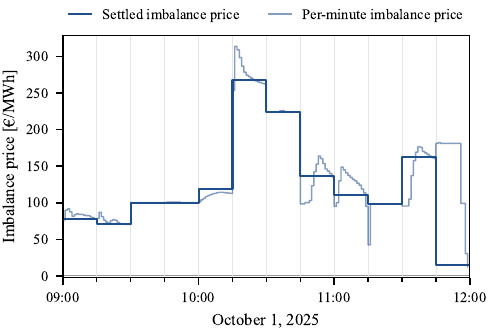}
  \caption{Settled imbalance price and the per-minute estimates of the TSO for a three-hour window.}
  \label{fig:pm_price}
\end{figure}

To give market participants the most recent and accurate overview of the system state, Elia publishes per-minute estimates of the imbalance price components and the activated balancing volumes. Figure \ref{fig:pm_price} displays the settled imbalance price per quarter hour and its per-minute estimates for a three-hour window. For some ISPs, the per-minute estimate is correct from the first minute, while the estimates in other ISPs oscillate or converge to the settled price until the end of the quarter hour.

Lastly, Elia joined the IGCC, PICASSO, and MARI platforms on October 1, 2012, November 26, 2024\footnote{\url{www.elia.be/en/newsroom/2024/11/20241128_picasso-press-release}}, and May 21, 2025\footnote{\url{www.elia.be/en/newsroom/2025/05/20250523_elia-transmission-belgium-gains-access-to-mari}}, respectively.
\section{Methodology}\label{sec:method}

\subsection{Model Predictive Control Framework}
The implicit balancing strategy in this work is based on a model predictive control framework, with equal focus on the forecasting and optimization methodology. This subsection covers the general MPC settings, while subsections \ref{sec:forecast} and \ref{sec:control} respectively cover the forecasting and optimization stages.

\begin{figure*}[t]
  \centering
  \includegraphics[width=\textwidth]{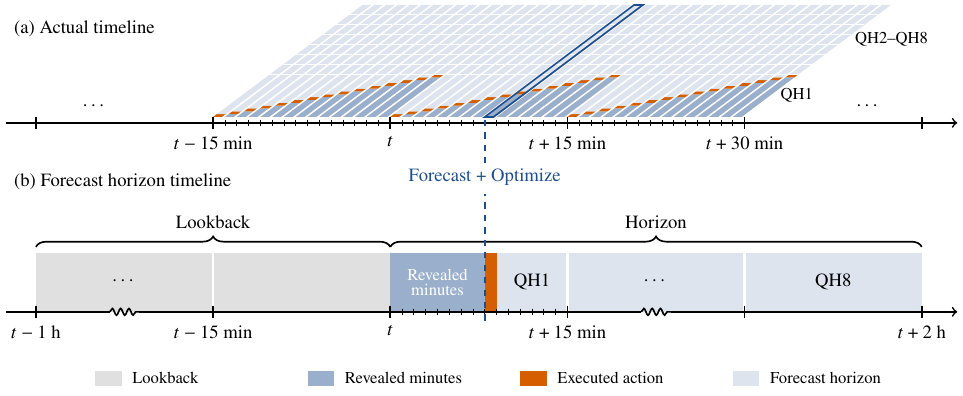}
  \caption{Model predictive control timeline. (a) Each minute, we produce an imbalance price forecast and solve a battery optimization problem, which yields a new control setpoint. (b) In the forecast horizon timeline, one hour of historical lookback is used to make predictions, together with the per-minute information that is revealed during the current quarter hour (QH1). Future information is included across the forecast horizon, which corresponds with 8 settlement periods.}
  \label{fig:timeline}
\end{figure*}

With our MPC approach, the goal is to calculate a new setpoint for our flexible asset every minute. Figure \ref{fig:timeline} visualizes both the actual time axis and the forecast horizon timeline. Each minute of the ISP, both the forecast and optimization steps are executed for the next 8 settlement periods, as detailed in the bottom panel. As the MPC algorithm progresses within a quarter hour, more system information is published (represented by the revealed minutes), and the remaining part of the current settlement period (QH1) becomes smaller. The lookback period refers to the window that is used to construct historical input features for the forecasting part. In this work, it is assumed that there is no publication delay in the per-minute and quarter-hourly variables, so the lookback period stretches until the start of QH1, and the revealed minutes reach until the start of the decision minute.

\subsection{Forecasting}\label{sec:forecast}

\subsubsection{Input Features}
The performance of data-driven forecasting models strongly relies on informative input data. Elia provides useful data through their OpenData platform\footnote{\url{https://opendata.elia.be}}, including imbalance price and system imbalance components at quarter-hourly and per-minute granularity, balancing reserves activations, generation schedules, renewables forecasts and measurements, and cross-border flows and schedules. Another valuable input is the day-ahead price, which can be fetched from the ENTSO-E transparency platform.

Table \ref{tab:features} lists the features that will be used for imbalance price forecasting in this research. The first two columns describe the collected input features. The third column denotes the covariate resolution. The day-ahead price has both hourly and quarter-hourly resolution, as the day-ahead market time unit refined on October 1, 2025. The fourth column contains the availability of input features at the time of forecasting. Historical inputs are considered within the lookback window, while future covariates are used across the forecast horizon.

This feature collection provides a starting point for the forecasting models. Each of the forecasting methods will perform its own feature selection on this input set, either implicitly through regularisation, or explicitly with hyperparemeter optimization.

\begin{table}[t]
  \centering
  \caption{Input features used for imbalance price forecasting. Both historical and future covariates are considered, as well as quarter-hourly and per-minute granularities.}
  \label{tab:features}
  \footnotesize
  \begin{tabular}{@{}llll@{}}
    \toprule
    Group & Feature & Res. & Availability \\
    \midrule
    Price & Imbalance price (target) & \multirow{2}{*}{QH} & Historical \\
          & Imbalance price floor, cap & & Historical \\
    \cmidrule(l){2-4}
    & Estimated imbalance price & 1 min & Historical \\
    \cmidrule(l){2-4}
          & DA price & H/QH & Hist./future \\
    \midrule
    System state & System imbalance & \multirow{2}{*}{QH} & \multirow{4}{*}{Historical} \\
          & Area control error & & \\
    \cmidrule(l){2-3}
          & Estimated system imbalance & \multirow{2}{*}{1 min} & \\
          & Estimated area control error & & \\
    \midrule
    Balancing & IGCC volume (up/down) & \multirow{4}{*}{QH} & \multirow{4}{*}{Historical} \\
          & aFRR price, volume (up/down) & & \\
          & mFRR SA volume (up/down) & & \\
          & mFRR DA volume (up/down) & & \\
    \midrule
    Generation & Generation per fuel type & \multirow{3}{*}{QH} & \multirow{3}{*}{Historical} \\
          & Measured wind/solar & & \\
          & Wind/solar forecast error & & \\
    \midrule
    Forecasts & DA generation per fuel type & \multirow{2}{*}{QH} & \multirow{2}{*}{Future} \\
          & Wind/solar forecast & & \\
    \midrule
    Cross-border & DA nominations FR, UK & QH & Future \\
    \bottomrule
  \end{tabular}
\end{table}

\subsubsection{Forecasting Methods}
\paragraph{Baselines}
We consider three simple baselines. The first is a naive persistence model, which assumes the most recent settled imbalance price for every ISP of the horizon. A second baseline takes the day-ahead price as the imbalance price forecast. The third baseline is Elia's per-minute estimate of the imbalance price, which is mainly relevant in the current quarter hour (QH1). Under the hood, Elia's estimate is calculated with the imbalance price formula based on the most recent information of the system state.

\paragraph{LEAR}
The lasso-estimated autoregressive (LEAR) model is a linear model regularised with an L1 penalty~\cite{uniejewski}, which implicitly performs additional feature selection. For the model implementation, we extend the open-source code of~\cite{lagoForecastingDayaheadElectricity2021}, which was originally developed for day-ahead price forecasting. As linear models are cheap to train, we develop 120 ($8\times15$) different models, one for each possible combination of the ISP in the horizon, and the minute within the current ISP. Each model is trained on the features that are available and relevant for its forecast timing.

\paragraph{XGBoost}
XGBoost builds a gradient-boosted ensemble of decision trees to produce forecasts~\cite{xgb}. To determine the optimal set of hyperparameters, we make use of the tree-structured Parzen estimator of the \textit{hyperopt}~\cite{hyperopt} package. 
The hyperopt process runs sequentially for 100 iterations. Both the training and validation phase make use of the mean square error (MSE) as loss function. A squared training loss was preferred over the mean absolute error (MAE), as the bias minimization of the forecast mean proved to be beneficial for the implicit balancing profit.

As opposed to the LEAR model, now we train only 15 forecasting models which produce 8 output values at once. Again, each model only receives the input features that are available at that specific minute of the current ISP.

\paragraph{Deep Neural Network}
The deep neural network (DNN) is a fully connected feed-forward network based on the open-source implementation of~\cite{lagoForecastingDayaheadElectricity2021}. In line with the findings of Ganesh and Bunn~\cite{ganeshForecastingImbalancePrice2024}, the DNN uses two hidden layers. As for XGBoost, we perform hyperparameter optimization for a selected set of parameters and search ranges, inspired by~\cite{lagoForecastingDayaheadElectricity2021}. The search space now also includes the input feature set, which allows to add an extra layer of feature selection and reduce the size of the input layer.
Around half of the features are kept as actual inputs for the forecasting model. In the training stage, the DNN makes use of the Huber loss, in order to minimize the bias of the forecast mean, while also limiting the impact of extreme price events in the loss function. The networks were also trained with the more standard MSE, but this led to the explosion of certain weights in the network, ultimately causing unrealistic predictions.

Similar to XGBoost, we train 15 different models that issue forecasts at different minutes within the current quarter hour.

\paragraph{Ensemble}
In electricity price forecasting, a combination of accurate forecasts is known to produce an even more accurate forecast, as the errors of the individual predictions partly cancel out~\cite{weron}. In this work, we produce an ensemble forecast $\hat{\pi}^{\mathrm{ens}}$ as a weighted average of $m$ constituent forecasts $\hat{\pi}^{(k)}$, where the weights are determined with their inverse MSE:
\begin{equation}\label{eq:ensemble}
  \hat{\pi}^{\mathrm{ens}} = \frac{\sum_{k=1}^{m} \hat{\pi}^{(k)} / \mathrm{MSE}_k}{\sum_{k=1}^{m} 1 / \mathrm{MSE}_k}.
\end{equation}
In this formulation, the MSE of each component is computed over a trailing 7-day window to always select the most accurate forecast in a certain period. The ensembling of the predictions is done separately for each horizon step and minute position.

\subsubsection{Evaluation metrics}
Forecasts are evaluated with the mean absolute error (MAE) and the root mean square error (RMSE). The RMSE penalises large errors more heavily and is therefore particularly relevant for implicit balancing, where extreme price events carry significant financial value.

\subsection{Optimisation Problem}\label{sec:control}

\subsubsection{Formulation}
For implicit balancing with a BESS, the deterministic MPC strategy leads to the following optimisation problem across the control horizon:
\begin{subequations}\label{eq:mpc}
\begin{align}
  \max_{\mathbf{P}^{\mathrm{ch}},\mathbf{P}^{\mathrm{dis}}}\;
    & \sum_{\tau=1}^{8} \hat{\pi}_\tau \bigl(P^{\mathrm{dis}}_\tau - P^{\mathrm{ch}}_\tau\bigr)\Delta t_\tau \nonumber\\
    & - c^{\mathrm{cyc}} \sum_{\tau=1}^{8} \Bigl(\eta_{\mathrm{ch}} P^{\mathrm{ch}}_\tau + \frac{P^{\mathrm{dis}}_\tau}{\eta_{\mathrm{dis}}}\Bigr)\Delta t_\tau \nonumber\\
    & - c^{\mathrm{term}} \bigl(E_8 - E^{\mathrm{tgt}}\bigr)^2 \label{eq:mpc_obj}\\
  \text{s.t.}\;
    & E_\tau = E_{\tau-1} + \Bigl(\eta_{\mathrm{ch}} P^{\mathrm{ch}}_\tau - \frac{P^{\mathrm{dis}}_\tau}{\eta_{\mathrm{dis}}}\Bigr)\Delta t_\tau \label{eq:mpc_soc}\\
    & \underline{E} \le E_\tau \le \overline{E} \label{eq:mpc_elim}\\
    & 0 \le P^{\mathrm{ch}}_\tau \le P_{+} u_\tau \label{eq:mpc_ch}\\
    & 0 \le P^{\mathrm{dis}}_\tau \le P_{-}(1-u_\tau) \label{eq:mpc_dis}\\
    & u_\tau \in \{0,1\} \label{eq:mpc_bin}
\end{align}
\end{subequations}
where $\tau$ indexes all ISPs in the control horizon. The decision variables $P^{\mathrm{ch}}_\tau$ and $P^{\mathrm{dis}}_\tau$ denote the average charging and discharging power in step $\tau$, $E_\tau$ is the energy content of the battery at the end of step $\tau$, and $u_\tau$ is a binary variable that equals one when the battery charges. The initial energy content $E_0$ is always equal to the measured state of charge at the time of the solve. The length of step $\tau$ is represented by $\Delta t_\tau$. If the problem is solved every settlement period, then $\Delta t_\tau$ equals 15 minutes in all ISPs of the control horizon. However, the main focus of this paper is to control the battery every minute, so that $\Delta t_\tau$ varies between 1 and 15 minutes for the current settlement period (i.e., $\tau=1$). 

Further, $\hat{\pi}_\tau$ represents the imbalance price forecast, $\eta_{\mathrm{ch}}$ and $\eta_{\mathrm{dis}}$ are the charging and discharging efficiencies, $P_{+}$ and $P_{-}$ are the maximum charging and discharging power, $\underline{E}$ and $\overline{E}$ are the lower and upper bounds of the energy content, $c^{\mathrm{cyc}}$ corresponds with a tunable cycling penalty, and $c^{\mathrm{term}}$ weighs the deviation of the final energy content $E_8$ from a predefined target $E^{\mathrm{tgt}}$.

The objective function \eqref{eq:mpc_obj} consists of three terms. The first term is the implicit balancing profit over the horizon, assuming that imbalances are settled at the imbalance price forecast. The second term represents the cycling penalty, which scales linearly with battery cycles. Rather than realistically representing the actual degradation of the battery system, this term will be used to tune the final number of cycles across the case study period. The third term is a quadratic terminal penalty, which nudges the battery to a state of charge target by the end of the control horizon. Without this term, the optimal solution tends to fully drain the battery, neglecting interesting discharge opportunities beyond the lookahead period.

The first constraint~\eqref{eq:mpc_soc} couples the battery power with its energy content, accounting for charge and discharge losses. Eqs.~\eqref{eq:mpc_elim}--\eqref{eq:mpc_dis} keep the energy content and power within their limits. Together with the binary variable in \eqref{eq:mpc_bin}, Eqs.~\eqref{eq:mpc_ch} and \eqref{eq:mpc_dis} also prevent the battery from charging and discharging at the same time. Due to the quadratic terminal penalty and the binary variables, the optimization problem \eqref{eq:mpc} becomes a convex mixed-integer quadratic program (MIQP), which is solved with SCIP \cite{hojny2025scipoptimizationsuite100}. As the problem is small, a single solve only takes 0.9~ms on average on a single core of an Apple M5 processor with 16~GB of RAM, which is well within the time limits to perform per-minute control.

In the proposed formulation of the optimisation problem, we assume that our implicit balancing actions do not influence the imbalance price formation. This price-taker assumption is reasonable for small flexibility volumes, so in the remainder of this work we consider a 1 MW / 2 MWh battery system. In Belgium, a setup of this size is rather common, as so-called pass-through contracts allow small behind-the-meter systems to be exposed to imbalance prices without being a BRP themselves \cite{elia2019afrr}.

\subsubsection{Benchmarks}
The main focus of this research is on the deterministic MPC strategy at minute level. As a first benchmark, these results will be compared with the same control strategy that only updates battery decisions every quarter hour. In addition, we consider three alternative methods to benchmark the results.

\paragraph{Perfect Foresight} 
The same MPC strategy is performed every quarter hour with perfect foresight of the imbalance prices over the 2-hour horizon. Per-minute control is not needed here, as the exact prices are already known at the start of the settlement period. This method will provide an upper bound for the attainable profit with MPC.

\paragraph{Per-minute SI Rule}
Based on the estimated system imbalance within a settlement period, we define a naive rule-based control strategy that charges when the system is long, and discharges when the system is short in energy. To limit the number of battery cycles in this strategy, the rule only fires when the absolute value of the SI exceeds a tuned threshold $\theta$.

\paragraph{Day-ahead Optimisation}
A common, more risk-averse alternative to implicit balancing is day-ahead optimisation. For small battery systems (as we are considering in this work), imbalance price exposure is not standard, and hence day-ahead steering is a common baseline. In this approach, all battery flexibility is nominated in the day-ahead market to capture day-ahead price spreads over the course of the day. In this work, we assume perfect foresight of day-ahead prices, so that the financial results will be slightly optimistic. Again, to control the number of battery cycles, a degradation penalty is added to the optimization objective.

\section{Case Study Setup}\label{sec:setup}

\subsection{Data and Test Period}
To avoid any seasonal effects in the results, the implicit balancing case study is run over the course of a full year, from October 1, 2025 until September 30, 2026. The start date of the test period also marks the change to a market time unit of 15 minutes in the day-ahead market. 

Across the test set, the forecasting models are recalibrated every 30 days to keep track of changing market dynamics. For each component of the ensemble, the forecaster training is done with a rolling calibration window of one year. The hyperparameter optimization is executed only once, before the first recalibration of the test period, and all subsequent forecast trainings reuse this set of hyperparameters. In this process, the first 9 months of the calibration window are used for the train set, while the last 3 months serve as validation set.

With these settings, the first forecaster training window starts on October 1, 2024. As Elia already joined the PICASSO platform on November 26, 2024, the influence of training data points before this regime change remains limited.

\subsection{BESS and MPC Parameters}
Table \ref{tab:battery} lists the case study parameters that define the battery system and the MPC strategy. To justify the price-taker assumption, we consider a relatively small BESS of 1 MW / 2 MWh. In realistic scenarios, the battery is limited to an 80\% depth of discharge, which translates to energy limits at 10\% and 90\% of the maximum energy content. The charge and discharge efficiencies are both set to 96\%.

The MPC algorithm uses a 2-hour horizon, and is resolved every minute in the main scenario, while the quarter-hourly and perfect foresight benchmarks solve the problem every 15 minutes. The terminal penalty weight was determined to obtain the highest gross profit over the test year. The target value for the terminal penalty was set to the middle value of the battery energy range, in this case 1 MWh. The cycling penalty was tuned to average one battery cycle per day over the course of the test period, which allows for a better comparison between the control methods.

\begin{table}[t]
  \centering
  \caption{BESS and MPC parameters.}
  \label{tab:battery}
  \begin{tabular}{@{}lll@{}}
    \toprule
    Group & Parameter & Value \\
    \midrule
    \multirow{4}{*}{BESS} & System & 1~MW / 2~MWh \\
      & $P_{+}$, $P_{-}$ & 1~MW, 1~MW \\
      & $\underline{E}$, $\overline{E}$ & 0.2~MWh, 1.8~MWh \\
      & $\eta_{\mathrm{ch}}$, $\eta_{\mathrm{dis}}$ & 0.96, 0.96 \\
    \midrule
    \multirow{3}{*}{MPC} & $E^{\mathrm{tgt}}$ & 1~MWh \\
      & $c^{\mathrm{term}}$ & $4\cdot10^{4}$~\euro{}/MWh$^2$ \\
      & $c^{\mathrm{cyc}}$ & Tuned to 1 cycle/day (Table~\ref{tab:trading}) \\
    \bottomrule
  \end{tabular}
\end{table}

\section{Results}\label{sec:results}

\subsection{Forecasting Performance}
\begin{figure}[t]
	\centering
	\includegraphics[width=\columnwidth]{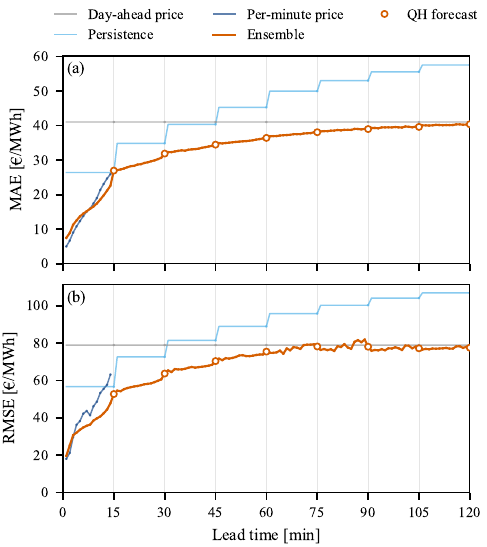}
	\caption{Forecast (a) MAE and (b) RMSE as a function of lead time over the test year. Lead time is defined as the remaining time to the end of a settlement period. The quarter-hourly (QH) forecast is issued at the start of an ISP, and is a subset of the per-minute ensemble. For the RMSE, all prices are floored at $-3000$~\euro{}/MWh, so that the $-15\,000$~\euro{}/MWh event of April 6, 2026 does not distort the accuracy trends.}
	\label{fig:mae}
\end{figure}

Figure \ref{fig:mae} shows the accuracy of all considered forecasting methods as a function of lead time, which is defined as the remaining time to the end of a settlement period. As forecasts are issued each minute with horizons of 8 ISPs, we obtain 120 different lead times. The top panel shows the MAE, while the bottom plot displays the RMSE. On April 6, 2026, Belgian imbalance prices reached $-15\,000$~\euro{}/MWh for several ISPs, which distorts the trends in the RMSE profiles. To limit the effect of this event, actual prices are floored to $-3\,000$~\euro{}/MWh in the RMSE calculation. Table \ref{tab:forecast} summarizes the forecast performance of each method for the most important lead times, considering both MAE and RMSE.

The day-ahead price forecast does not change throughout the day, so the prediction accuracy remains the same regardless of lead time. The persistence prediction is based on the last settled price; it does not change within the current settlement period. Consequently, its error profile shows a staircase pattern as a function of lead time, which rises quickly as the last settled price becomes less informative. At a lead time of 15 minutes, the naive forecast performs well in terms of MAE. 

The accuracy of Elia's per minute imbalance price estimates is shown for short lead times only, as they are meant to estimate the price of the current ISP. At the start of an ISP, the MAE of Elia's estimates is similar to that of the most recent settled price. As the quarter hour progresses, Elia keeps on refining its estimated price with updated system information, reaching very low MAE values at the end of the ISP. Because Elia's running estimates are based on the imbalance price formula~\cite{elia_2024}, and hence the sign of the system imbalance, the per-minute values can exhibit large swings within an ISP (e.g., the last quarter hour in Fig.~\ref{fig:pm_price}). These price swings have a negative impact on the RMSE of this baseline.

The machine learning methods have complementary strengths in terms of forecasting accuracy (Table~\ref{tab:forecast}). The LEAR model yields very accurate predictions for the price of the current ISP, leaning heavily on the most recent available information. For longer lead times, XGBoost and the DNN produce more accurate predictions. In terms of MAE, the ML methods only outperform the Elia estimate at the start of the quarter hour. For short lead times, the imbalance price formula is superior to minimize the MAE. In terms of RMSE however, our forecasting models are significantly better than Elia's estimates, right until the final minutes of the ISP.

Due to the complementary accuracy results of each of its components, the ensemble yields the best overall prediction. For both accuracy metrics, the performance with respect to the best single model is improved or closely matched across the full forecast horizon. In terms of RMSE, the ensemble improves Elia's estimates significantly for the largest part of the settlement period.

For quarter-hourly control, we use a subset of the per-minute ensemble forecast, indicated with the white circles. These predictions are produced at the start of the settlement period, without any per-minute information. Compared with this QH forecast, the per-minute updates reduce the average MAE and RMSE in the first ISP with 40\% and 28\% respectively.

\begin{table*}[t]
  \centering
  \caption{Forecast performance for the most important lead times. The end and start of QH1 respectively correspond with a lead time of 1 and 15 minutes. The QH1 average and QH2--8 columns contain averaged results over all forecasts in this range. Again, for the RMSE results, prices are floored at $-3000$~\euro{}/MWh.}
  \label{tab:forecast}
  \begin{tabular}{@{}lcccccccc@{}}
    \toprule
    & \multicolumn{4}{c}{MAE} & \multicolumn{4}{c}{RMSE} \\
    \cmidrule(lr){2-5}\cmidrule(l){6-9}
    Model & QH1 end & QH1 start & QH1 avg. & QH2--8 & QH1 end & QH1 start & QH1 avg. & QH2--8 \\
    \midrule
    Day-ahead price & 41.0 & 41.0 & 41.0 & 41.0 & 79.0 & 79.0 & 79.0 & 79.0 \\
    Persistence & 26.4 & \textbf{26.4} & 26.4 & 48.1 & 56.7 & 56.7 & 56.7 & 93.7 \\
    Elia per-minute & \textbf{5.0} & -- & \textbf{15.8} & -- & \textbf{18.1} & -- & 44.4 & -- \\
    \midrule
    LEAR & 7.2 & 29.2 & 17.4 & 39.2 & 19.9 & 56.0 & 40.6 & 78.1 \\
    XGBoost & 10.6 & 27.3 & 18.6 & 37.5 & 42.1 & 57.9 & 50.4 & 74.2 \\
    DNN & 13.2 & 30.6 & 19.3 & 37.3 & 24.0 & 57.4 & 41.4 & 74.6 \\
    \midrule
    Ensemble & 7.5 & 27.0 & 16.2 & \textbf{36.2} & 19.7 & \textbf{52.8} & \textbf{37.9} & \textbf{72.9} \\
    \bottomrule
  \end{tabular}
\end{table*}

\begin{figure}[t]
	\centering
	\includegraphics[width=\columnwidth]{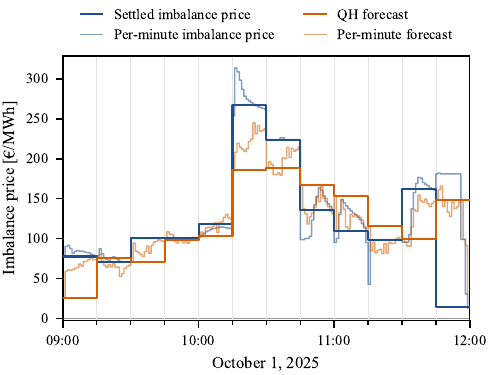}
	\caption{Quarter-hourly (QH) and per-minute ensemble forecast of the current ISP's imbalance price, for the window of Fig.~\ref{fig:pm_price}.}
	\label{fig:forecast}
\end{figure}

Figure \ref{fig:forecast} repeats the settled imbalance prices and per-minute estimates shown in Fig.~\ref{fig:pm_price}, now adding the quarter-hourly and per-minute ensemble forecasts as well. To keep the figure readable, only predictions with a lead time shorter than 15 minutes are shown. The quarter-hourly forecast is the same for the whole ISP, as it is not updated with new information. The per-minute prediction also receives Elia's price estimates, which allows to refine the forecast as the quarter hour progresses. Typically the ensemble prediction undershoots Elia's signal, which may be beneficial. For example, in the last ISP of the shown window, the per-minute estimate was wrong initially, and a conservative forecast was more accurate. 

\subsection{Implicit Balancing Performance}
\begin{figure}[t]
  \centering
  \includegraphics[width=\columnwidth]{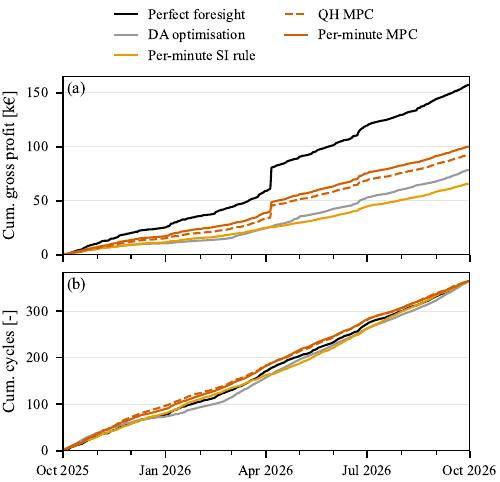}
  \caption{(a) Cumulative gross profit and (b) cumulative number of battery cycles across the test year for a 1 MW / 2 MWh BESS. All strategies were tuned to average one cycle per day.}
  \label{fig:cumprofit}
\end{figure}

Figure \ref{fig:cumprofit} summarizes the implicit balancing performance for all control strategies across the test year. The top plot shows the cumulative gross profit over time, not including any kind of costs such as degradation costs or tariffs. The bottom panel shows the cumulative number of cycles, which was tuned to average one cycle per day for each strategy. The tuning approach is preferred over a hard daily cycling constraint, so that each control method is free to cycle more when price conditions are more volatile.

Table \ref{tab:trading} lists the final implicit balancing results for each strategy. The second column shows the cycling penalty or decision threshold for each method. For the MPC and day-ahead optimisation strategies, the tuned cycling penalty is very similar. For perfect foresight on the other hand, the tuned value is much higher, as all beneficial price spreads in the next two hours are known when solving the optimization problem. The rule-based control was tuned to charge when the estimated SI is lower than $-151$~MW or discharge when the SI estimate is higher than $151$~MW, which respectively correspond with the 15.7th and 79.6th percentile of the actual SI.

The last two columns show the absolute value of the gross implicit balancing profit, and relative values with respect to the perfect foresight result. Despite the coupling of European balancing markets, imbalance price spreads are still sufficient to obtain the best financial results with the right MPC strategy. Per-minute control achieves the best performance, capturing 64\% of the perfect foresight profit. When decisions are only updated every quarter hour, the performance drops with 8\%, reaching only 59\% of the PF ceiling. Each of the implicit balancing strategies achieves large balancing profits, as they benefit from large price spreads caused by imbalance price spikes. A clear example is the jump in gross profit on April 6, 2026, where imbalance prices reached $-15000$~\euro{}/MWh.

Since the change to a market time unit of 15 minutes, the day-ahead market has exhibited interesting price spreads for battery systems, most notably in the spring of 2026. Despite these favorable conditions, day-ahead optimisation earns only half the profit of the PF reference with implicit balancing.

The rule-based control yields the lowest profit, reaching about 42\% of the perfect foresight result. Clearly, mitigating extreme SI scenarios is not a good strategy, as it does not account for the imbalance price in any way.

\begin{table}[t]
  \centering
  \caption{Implicit balancing performance for a 1 MW / 2 MWh BESS between October 1, 2025 and September 30, 2026. The cycling penalty $c^{\mathrm{cyc}}$ and threshold $\theta$ were tuned to obtain one battery cycle per day on average.}
  \label{tab:trading}
  \begin{tabular}{@{}lccc@{}}
    \toprule
    Method & $c^{\mathrm{cyc}}$, $\theta$ & Gross profit [k\euro{}] & \% of PF \\
    \midrule
    Perfect foresight & 42.8~\euro{}/MWh & 157.1 & 100 \\
    DA optimisation & 18.2~\euro{}/MWh & 78.3 & 49.9 \\
    Per-minute SI rule & 151~MW & 65.6 & 41.8 \\
    QH MPC & 18.7~\euro{}/MWh & 92.2 & 58.7 \\
    Per-minute MPC & 17.9~\euro{}/MWh & \textbf{100.1} & \textbf{63.7} \\
    \bottomrule
  \end{tabular}
\end{table}

\subsection{System Impact}
Beyond the financial performance of price-taking BRPs, it is also interesting to consider the impact of each control strategy on the general system imbalance. Table \ref{tab:system} shows the delivered balancing energy for each control approach. As each strategy was tuned to achieve the same total cycles over the test period, the total balancing energy is similar for each case.

With day-ahead optimisation, the battery actions have already been nominated in the day-ahead market, so the battery is not really delivering balancing energy. However, it is still insightful to analyze the timing of the control actions with respect to the system imbalance. Surprisingly, two thirds of the delivered energy with day-ahead optimisation mitigate the SI. On average, the Belgian system is short during the morning and evening demand peaks (which coincide with high DA prices), and long during the day when DA prices are low.

The per-minute SI rule delivers the most useful balancing energy, even outperforming the perfect foresight result. Although the outcome of the SI rule seems very useful at first, the perfect foresight strategy is still preferred because it generates more implicit balancing profit. As the imbalance price reflects the cost of balancing, a higher profit for the battery operator indicates that its actions are also more valuable to the TSO. With the rule-based control, the battery delivers most balancing energy when prices are low and supply is abundant, which is not as useful for the system operator.

Quarter-hourly MPC delivers slightly less mitigating balancing energy compared to perfect foresight, but it outperforms per-minute control in terms of helpful balancing energy. As before, this does not necessarily mean that QH MPC is the preferred control strategy for the TSO. The per-minute approach still generates more implicit balancing profit, which creates more balancing value because of the timing of the battery actions. In addition, the system benefits of per-minute control are still significant, as 83.4\% of the resulting balancing energy helps to restore the system balance.

\begin{table}[t]
  \centering
  \caption{Delivered balancing energy for each control strategy. The BESS actions mitigate (aggravate) the SI when the average BRP's imbalance during an ISP has the opposite (same) sign compared to the system imbalance.}
  \label{tab:system}
  \begin{tabular}{@{}lcc@{}}
    \toprule
    & \multicolumn{2}{c}{Balancing energy [MWh]} \\
    \cmidrule(l){2-3}
    Method & Mitigating & Aggravating \\
    \midrule
    Perfect foresight & 1277 & 179 \\
    Day-ahead optimisation & 959 & 494 \\
    Per-minute SI rule & 1417 & 36 \\
    QH MPC & 1248 & 211 \\
    Per-minute MPC & 1186 & 236 \\
    \bottomrule
  \end{tabular}
\end{table}

\begin{figure}[t]
	\centering
	\includegraphics[width=\columnwidth]{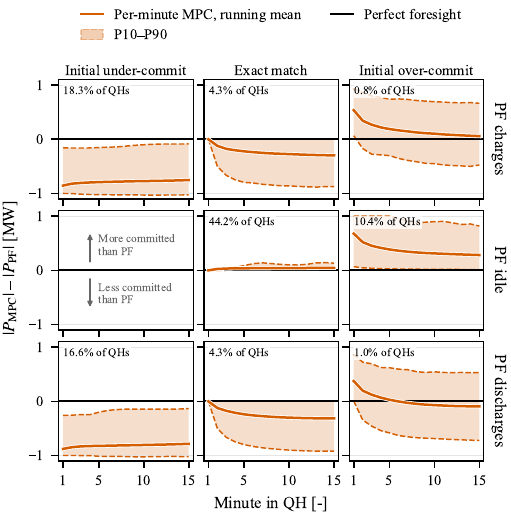}
	\caption{Behaviour of the per-minute MPC within one settlement period, represented by the difference with perfect foresight decisions, which were computed with the same state of charge. The rows correspond with the PF action, while the columns represent the decision taken at the first ISP minute.}
	\label{fig:commitment}
\end{figure}

The per-minute control strategy achieves this superior performance by updating the setpoints every minute. Figure \ref{fig:commitment} analyses how the optimal actions change as the settlement period progresses. Each panel plots the difference between the absolute values of the MPC and PF setpoints. Hence, positive values mean that the control strategy acts more extremely compared to perfect foresight, while negative values indicate undercommitted setpoints with respect to the optimal decision. The rows consider different PF decisions, while the columns are split according to the initial commitment in the first minute.

When the first decision of the quarter hour is too conservative (leftmost column), the per-minute control leads to slightly more ambitious setpoints in the correct direction. By definition, it is not possible to undercommit when the perfect setpoint is zero. When the first decision of the QH is correct, the per-minute control can lead to wrong decisions. Fortunately, these effects are more than compensated by correcting overly ambitious schedules (rightmost column). In 10\% of all quarter hours, per-minute control can notably scale down charging decisions when the battery should have been idle.

\section{Conclusion}\label{sec:conclusion}

To support implicit balancing, TSOs may publish real-time system updates. We developed a per-minute ensemble forecast that leverages this information, improving the MAE of quarter-hourly predictions with 40\% in the current ISP. In terms of RMSE, the ensemble outperformed the TSO estimates until the final three minutes of the running quarter hour.

With per-minute model predictive control, the initial quarter-hourly setpoints can be corrected in the right direction during the settlement period. These updated decisions improve quarter-hourly control with 8.6\%, capturing 63.7\% of the profit obtained with perfect foresight. Beyond profit, 83.4\% of the delivered balancing energy mitigated the system imbalance with the proposed control strategy. As more European countries adopt implicit balancing, this research proves both the financial and societal value of price-taking flexible assets reacting to real-time price signals.

\bibliographystyle{IEEEtran}

{\footnotesize
\bibliography{bstcontrol,references}}

\vfill

\end{document}